\documentclass[10pt,journal,letterpaper]{IEEEtran}
\usepackage{xcolor}
\usepackage{amsmath,amssymb,graphicx,booktabs,array,cite}
\usepackage{microtype,xurl,flushend}
\usepackage[caption=false,font=footnotesize]{subfig}
\usepackage[hidelinks,pdfencoding=auto]{hyperref}
\hypersetup{
  pdfauthor={Heyou Liu, Jiajie Xu, and Zhiguo Ding},
  pdftitle={Generalized Pinching-Antenna Systems for Underwater Communications},
  pdfsubject={Generalized pinching-antenna systems with an optical fiber feed},
  pdfkeywords={generalized pinching antennas, node activation, guided attenuation, beamwidth design, outage probability, underwater optical communication}
}
\newtheorem{proposition}{Proposition}
\newtheorem{corollary}{Corollary}
\newenvironment{proof}{\begin{IEEEproof}}{\end{IEEEproof}}
\begin{document}
\bstctlcite{IEEEsettings}
\title{Generalized Pinching-Antenna Systems for Underwater Communications}
\author{Heyou~Liu,~\IEEEmembership{Member,~IEEE},
Jiajie~Xu,~\IEEEmembership{Member,~IEEE},
and Zhiguo~Ding,~\IEEEmembership{Fellow,~IEEE}%
\thanks{Heyou Liu and Zhiguo Ding are with the School of Electrical and Electronic Engineering, Nanyang Technological University, Singapore 639798, Singapore (e-mail: \{heyou.liu, zhiguo.ding\}@ntu.edu.sg).
Jiajie Xu is with the CEMSE Division, King Abdullah University of Science and Technology, Thuwal 23955, Saudi Arabia (e-mail: \mbox{jiajie.xu.1@kaust.edu.sa}).}}
\maketitle

\begin{abstract}
Generalized pinching antennas (GPAs) allow a transmitter to select an antenna close to the receiver it serves.
A shorter propagation distance is particularly beneficial in underwater optical communications, where absorption and scattering attenuate the direct beam exponentially with distance.
We propose an optical GPA system in which the leader of a swarm of underwater vehicles tows a fiber with switchable emission nodes.
In each time slot, the leader routes the light to the node closest to the scheduled follower, and a lens at that node directs the beam toward the receiver.
Closer node spacing shortens the longest underwater paths but increases the number of switches that attenuate the light reaching downstream nodes.
For equally spaced GPAs and a uniformly distributed follower, we derive the outage probability with pointing errors at both terminals.
By accounting for the loss to each node through an effective power threshold, we use one received-power distribution to select the number of GPAs and their common transmit half-angle.
For bounded pointing errors and sufficient angular coverage, we derive the minimum launch power for zero outage in closed form.
Below this threshold, we derive strict bounds on the optimal half-angle for continuous beam tuning and a necessary condition for a regular interior optimum.
For a fixed layout and nonzero receive pointing uncertainty, the minimum outage probability scales as $\varepsilon^5$ and the gap between the optimal and full-coverage half-angles is of order $\varepsilon^{8/3}$ as the relative power deficit $\varepsilon$ vanishes.
With $100$~m of fiber and $2$~W of launch power, optimizing the position and beamwidth of a single fixed outlet gives $24.23\%$ outage.
Five GPAs operating one at a time with a common half-angle of $26.13^\circ$ reduce outage to $0.885\%$.
\end{abstract}

\section{Introduction}
\label{sec:intro}
\subsection{Motivation}
A key advantage of generalized pinching antennas (GPAs) is that the transmitting antenna can be close to the intended receiver even when the signal source is far away~\cite{fukuda2022,ding2025,generalized}.
The separation between the transmitting antenna and the receiver is particularly important in underwater optical communications.
Although blue--green optical links can offer higher data rates and shorter propagation delays than acoustic links~\cite{farr2010,zeng2017}, absorption and scattering reduce the power in the direct beam exponentially with the distance traveled in water~\cite{arnon2010}.
As the beam spreads, the receiver aperture also collects a smaller fraction of the remaining power.
With optical GPAs distributed along a fiber, the light travels through water only from the selected GPA to the receiver.
Selecting a nearby GPA therefore reduces both losses even when the beam is perfectly aligned.

Consider, for example, a swarm of autonomous underwater vehicles (AUVs) surveying neighboring tracks~\cite{fiorelli2006}.
A bathymetric map collected along one track can help identify sites to photograph along another.
Transferring a detailed map may require a vehicle to leave its track.
In the sea trial reported in~\cite{lindzey2022}, an AUV moved closer to the support ship to upload a higher-resolution map before the operators selected imaging sites.
A high-rate link within the swarm would allow the leader to distribute such maps while the vehicles remain on their tracks.

A steerable optical terminal on the leader~\cite{weng2023} can point toward any of the followers, but the distance to a trailing follower may be too large for reliable communication.
Moving the transmitter to the end of a towed fiber can shorten the link to a trailing follower. However, it also increases the distance to followers traveling alongside the leader.
With optical GPAs, the leader can instead transmit from different positions along the same fiber.
In the time slot assigned to each follower, the leader activates the nearest emission node and steers its beam toward that follower.

Reducing the node spacing shortens the longest underwater paths.
With less propagation loss, the transmitter can use a wider beam to accommodate pointing errors.
However, adding nodes also introduces more switches along the fiber.
Each switch reduces the power available to the nodes downstream.
The choice of beamwidth therefore depends on both the node spacing and the loss per switch.

\subsection{Related Work}
\subsubsection{Implementations of GPAs}
In the dielectric implementation of Fukuda \emph{et al.}~\cite{fukuda2022}, the point of contact between a pinching antenna and the waveguide determines where the guided signal radiates into free space.
The GPA concept also includes antenna structures in which the transmitter selects among several fixed radiation points~\cite{generalized}.
For example, Wang \emph{et al.}~\cite{lcx} used controllable slots along a leaky coaxial cable and related the gain from radiating near a user to the attenuation along the cable.
In a radio stripe, the active antenna processing units distributed along a shared cable can themselves act as discrete pinching antennas~\cite{stripe}.
Along an optical fiber, switches select the emission point and a lens at the active node directs the light toward the receiver.

\subsubsection{Pinching-antenna placement and activation}
For antennas installed at fixed positions, Wang \emph{et al.}~\cite{wangNoma} selected the active set and its size to maximize the downlink sum rate.
In systems with several waveguides, antenna activation and resource allocation can be optimized jointly~\cite{activation}.
Even the best choice among installed antennas may yield a lower rate than continuous placement.
Cheng \emph{et al.}~\cite{discrete} quantified this gap in ergodic rate and derived the outage probability under discrete activation.
Previous studies have shown how waveguide attenuation affects antenna placement and beamforming~\cite{xupass2026}, as well as outage and average rate~\cite{tyrovolas2026}.
In a switched fiber, the loss to a given node also depends on how many switches precede it.
For example, inserting a node upstream of the last outlet reduces the power reaching that outlet even though the fiber length remains unchanged.
The light incurs this loss even when the added node does not emit.

\subsubsection{Fiber-fed underwater links and beamwidth design}
Underwater optical experiments have used fiber both to feed a single passive terminal~\cite{xu2017} and to emit light along a length of leaky plastic fiber~\cite{xuleaky2017}.
Sawa \emph{et al.}~\cite{sawa2022} used a fiber-coupled optical link to control an underwater vehicle.
Automatic beam alignment has also been demonstrated between vehicles~\cite{weng2023}.
Once the transmitter points toward a receiver, the choice of beamwidth still affects reliability.
Boluda-Ruiz \emph{et al.}~\cite{boluda2020} analyzed bit error probability under angular misalignment.
Ijeh \emph{et al.}~\cite{ijeh2021} studied the choice of beam divergence and receiver field of view for a vertical link.
For multihop networks, Celik \emph{et al.}~\cite{celik2020} derived divergence angles that account for location uncertainty and the availability of beam tracking.
In an optical GPA system, a beam wide enough to accommodate pointing errors near the fiber entrance may deliver too little power to a follower served by a downstream node.
We therefore choose the number of nodes and their common transmit half-angle jointly to minimize the outage probability over the formation.

\begin{figure*}[!t]
\centering
\subfloat[Switchable emission nodes on the towed fiber.\label{fig:system-swarm}]{%
  \includegraphics[width=.8\textwidth]{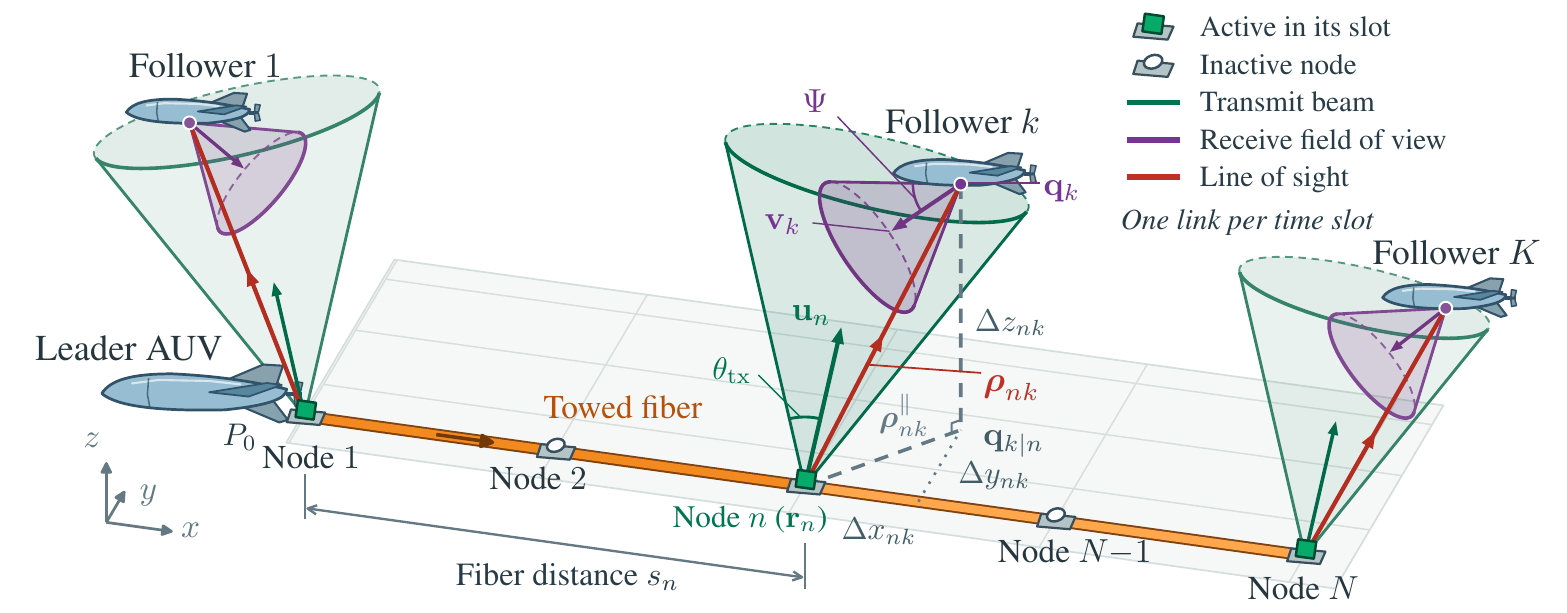}}
\par\noindent
\subfloat[Transmit beam at node $n$.\label{fig:system-tx}]{%
  \includegraphics[width=.85\columnwidth]{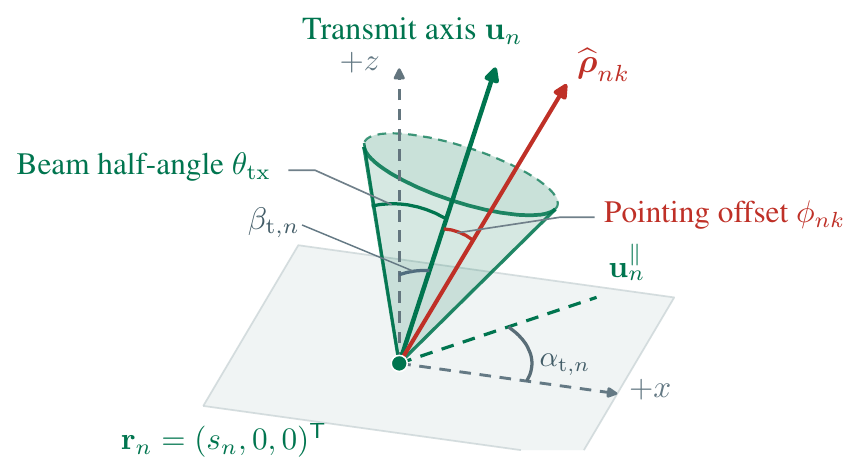}}\hfill
\subfloat[Receive field of view at follower $k$.\label{fig:system-rx}]{%
  \includegraphics[width=.85\columnwidth]{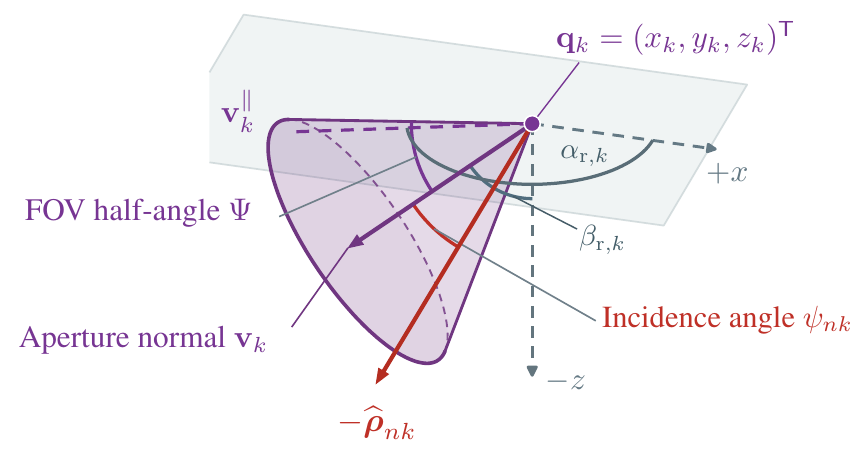}}
\caption{Fiber-fed optical GPA system serving an AUV swarm.
In (a), the red arrows show links served in separate time slots.
Each green square marks the node active in the corresponding slot.
Panels (b) and (c) illustrate the transmit pointing offset $\phi_{nk}$ and receive incidence angle $\psi_{nk}$, respectively.}
\label{fig:system}
\end{figure*}

\subsection{Contributions}
\label{sec:contributions}
Our main contributions are as follows.
\begin{enumerate}
\item We extend the GPA concept to underwater optical communications.
The leader of an AUV swarm selects an emission node on a towed fiber for each scheduled follower.
This allows the leader to shorten the underwater optical path without requiring the vehicles to leave their survey tracks.
\item For equally spaced nodes and a uniformly distributed follower, we show that the joint distribution of underwater range and absolute elevation is the same for all nodes under nearest-node activation.
We use this property to compute outage from one received-power distribution, with an effective threshold for each node.
We identify the weakest link and derive the minimum launch power for zero outage in closed form.
Below this threshold, we bound the optimal transmit half-angle for continuous tuning and give a necessary condition for a regular interior optimum.
For nonzero receive pointing uncertainty, we also determine how fast the gap to the full-coverage angle closes as the launch power rises toward this threshold.
\item We compare layouts at their respective optimal beamwidths to determine when an additional node reduces outage.
We derive the sensitivity of the minimum outage probability to the loss per switch and identify the ranges of fiber length and switch loss for which each layout is optimal.
\end{enumerate}

\section{System Model for Underwater Optical GPAs}
\label{sec:model}

\subsection{Fiber Feed and Switchable Emission Nodes}

Fig.~\ref{fig:system}(a) shows a leader towing an optical fiber with $N$ switchable emission nodes to serve $K$ followers.
The leader carries the laser.
Each node acts as a GPA at a fixed position along the fiber.

The followers share the downlink by time-division multiple access (TDMA)~\cite{xia2024}.
In the slot assigned to follower $k$, the leader selects the nearest node, say $n$, modulates the laser output with the intended data, and launches the light into the fiber.
Each node has a $1\!\times\!2$ optical switch that routes the light to either the next fiber segment or a local output fiber~\cite{fan2005,agiltron}.
The switches upstream of node $n$ pass the light along the cable.
At node $n$, the switch directs it into the local fiber, which feeds a transmit lens~\cite{xu2017}.
A steerable mount aims the resulting beam at the follower.

Only the emitting node is \emph{active}.
All other nodes are \emph{inactive}, including the upstream nodes whose switches still attenuate the guided signal. Table~\ref{tab:symbols} lists the principal notation.

\begin{table}[!t]
\caption{Principal notation for the optical GPA system}
\label{tab:symbols}
\centering\footnotesize
\setlength{\tabcolsep}{2pt}
\renewcommand{\arraystretch}{1.07}
\begin{tabular}{@{}l@{\hspace{.8em}}l@{}}
\toprule
Symbol & Meaning \\
\midrule
$N,\ K$ & Numbers of installed emission nodes and followers \\
$L,\ s_n$ & Cable length and distance along the fiber to node $n$ \\
$\mathbf r_n,\ \mathbf q_k$ & Positions of node $n$ and the aperture of follower $k$ \\
$\boldsymbol\rho_{nk},\ d_{nk}$ & Node-to-aperture displacement and its length \\
$n_k$ & Index of the node nearest follower $k$ \\
$\mathbf u_n,\ \mathbf v_k$ & Transmit axis and outward receive-aperture normal \\
$\phi_{nk},\ \psi_{nk}$ & Transmit pointing offset and receive incidence angle \\
$\theta_{\rm tx},\ \Psi$ & Beam half-angle and receive field-of-view half-angle \\
$P_{\mathrm{tx},n},\ P_{\rm sen}$ & Emitted optical power and receiver sensitivity \\
\bottomrule
\end{tabular}
\end{table}

\subsection{Geometry and Nearest-Node Activation}

As the leader maneuvers, the towed cable may bend and the emission nodes may shift.
Under steady tow in weak crossflow, tension tends to straighten a nearly neutrally buoyant cable~\cite{dowling1988}.
We consider a straight survey leg with the leader moving at approximately constant speed and depth.
We then approximate the mean cable centerline by a horizontal line along the track.

We use a coordinate system fixed to the leader, with its origin at the fiber entrance.
The $x$-axis points aft along the cable, the $y$-axis runs across the track, and $z$ increases upward.
We space $N\geq 2$ nodes uniformly along the fiber of length $L$, with the first and last nodes at its ends.
The guided distance to node $n$ is
\begin{equation}
 s_n=\frac{(n-1)L}{N-1},\qquad n\in\{1,\ldots,N\}.
 \label{eq:node-position}
\end{equation}
From $\mathbf r_n=(s_n,0,0)^{\mathsf T}$ the light travels through water to the aperture center $\mathbf q_k=(x_k,y_k,z_k)^{\mathsf T}$ of follower $k$.
The displacement is $\boldsymbol\rho_{nk}=\mathbf q_k-\mathbf r_n .$
Projecting $\mathbf q_k$ onto $z=0$ gives the point $\mathbf q_{k|n}$ in Fig.~\ref{fig:system}(a).
The horizontal component $\boldsymbol\rho_{nk}^{\parallel}$ has coordinates $\Delta x_{nk}=x_k-s_n$ and $\Delta y_{nk}=y_k$.
Together with the vertical separation $\Delta z_{nk}=z_k$, these determine the underwater path length
\begin{equation}
 d_{nk}=\sqrt{(x_k-s_n)^2+y_k^2+z_k^2}.
 \label{eq:model-distance}
\end{equation}
The line of sight has unit direction $\widehat{\boldsymbol\rho}_{nk}=
 \frac{\boldsymbol\rho_{nk}}{d_{nk}} .$

We assume that the position of the scheduled follower is uniformly distributed over $\mathcal Q=[0,L]\times[-W,W]\times[0,H]$, where $W$ is the cross-track half-width and $H$ is the maximum height of the follower's receive aperture above the cable.
Thus $d_{nk}>0$ almost surely.
Before transmission, the leader needs the relative position $\mathbf q_k$, which we assume known.
Acoustic positioning can provide these coordinates for optical acquisition~\cite{weng2023}.

Only the along-track term in~\eqref{eq:model-distance} depends on $n$.
If the emission point could move continuously along the guide, the shortest path would start at the projection of the receiver onto the guide~\cite{xupass2026}.
With installed nodes spaced by $\Delta=L/(N-1)$, the leader instead activates the node closest to that projection.
Since the nodes are numbered from 1, we add one to the nearest integer to $x_k/\Delta$ to obtain the node index,
\begin{equation}
 n_k=1+\left\lceil\frac{x_k}{\Delta}-\frac12\right\rceil .
 \label{eq:select-near}
\end{equation}
At a midpoint,~\eqref{eq:select-near} selects the lower index.
The leader informs the follower of $n_k$ before sending the data.
Although $x_k$ alone determines the active node, both terminals need all three coordinates to steer along the line of sight between the active node and the follower.

\subsection{Guided Loss and Underwater Propagation}

By~\eqref{eq:select-near}, the along-track separation between the follower and the active node does not exceed $\Delta/2$.
To reach node $n$, the light travels $s_n$ in the fiber and passes through $n-1$ switches.
The fiber contributes $\alpha_f s_n$~dB of loss and the upstream switches contribute $(n-1)\ell$~dB~\cite{foa2025}, where $\alpha_f$ is the fiber attenuation in dB per unit length and $\ell$ is the loss in dB per switch.
If the leader launches mean power $P_0$ and the local switch output and transmit optics have combined efficiency $\eta_{\rm t}$, the power emitted by node $n$ is
\begin{subequations}
\begin{equation}
 P_{\mathrm{tx},n}=\eta_{\rm t}P_0\,10^{-[\alpha_f s_n+(n-1)\ell]/10}.
 \label{eq:launch}
\end{equation}
For equally spaced nodes, $n-1=s_n/\Delta$.
Hence~\eqref{eq:launch} takes the usual form of distance-dependent guided loss in GPA systems~\cite{xupass2026}, with effective attenuation in dB per unit length given by
\begin{equation}
 \alpha_{\rm eff}(N)=\alpha_f+\frac{(N-1)\ell}{L}.
 \label{eq:effective-loss}
\end{equation}
\end{subequations}
Equation~\eqref{eq:effective-loss} shows that the switches contribute $\ell/\Delta$ to the attenuation per unit length.
For a fixed loss per switch, reducing the node spacing increases this contribution.

The transmit half-angle determines how widely each node spreads the remaining power.
We use a common setting $\theta_{\rm tx}\in(0,\pi/2]$ across nodes and followers.
The direct beam has uniform radiant intensity within a cone and zero intensity outside~\cite{arnon2010}.
Its solid angle is $\Omega_{\rm t}=2\pi(1-\cos\theta_{\rm tx}).$

Along an unobstructed path in homogeneous water, absorption and scattering reduce the direct power by a factor $\exp(-c_wd_{nk})$, where $c_w$ is the extinction coefficient~\cite{mobley2022}.
We neglect turbulence and scattered light entering the receiver.
A circular aperture of diameter $D$ has area $A=\pi D^2/4$.
When aligned, a small aperture subtends approximately $A/d_{nk}^2$ steradians at the node.
The ratio of this solid angle to $\Omega_{\rm t}$ gives the fraction $A/(\Omega_{\rm t}d_{nk}^2)$ of the direct beam that enters the receiver.
For a receiver with optical efficiency $\eta_{\rm r}$, the mean power at the aligned detector is~\cite{arnon2010}
\begin{equation}
 P^{\rm align}_{\mathrm{r},nk}=
 \frac{\eta_{\rm r}A P_{\mathrm{tx},n}}{\Omega_{\rm t}d_{nk}^2}\,
 \exp(-c_wd_{nk}).
 \label{eq:aligned-power}
\end{equation}

\subsection{Beam Steering and Residual Pointing Errors}

Even with camera-assisted tracking~\cite{park2024}, the transmit axis can deviate from $\widehat{\boldsymbol\rho}_{nk}$ and the receive normal from $-\widehat{\boldsymbol\rho}_{nk}$.
We take the relative position and both pointing errors to be constant over a packet.
Let $a_j$ and $e_j$ denote the commanded azimuth and elevation at the transmitter ($j=\mathrm t$) or receiver ($j=\mathrm r$).
Azimuth is measured from $+x$ toward $+y$ and elevation upward from the horizontal plane.
The unit vector for a direction $(a,e)$ is
\begin{equation}
 \mathbf h(a,e)=
 \big(\cos e\cos a,\;\cos e\sin a,\;\sin e\big)^{\mathsf T}.
 \label{eq:unit-direction}
\end{equation}
With azimuth error $w_j$ and elevation error $v_j$, the actual pointing direction is $\mathbf h(a_j+w_j,e_j+v_j)$.
Both errors are uniform on $[-\delta_j,\delta_j]$.
The four errors are mutually independent and independent of the follower position.

At the transmitter, the pointing error determines whether the beam illuminates the aperture.
Fig.~\ref{fig:system}(b) shows the actual transmit axis $\mathbf u_n$.
Its inclination $\beta_{\mathrm{t},n}$ is measured from $+z$, and $\alpha_{\mathrm{t},n}$ is the azimuth of its horizontal projection $\mathbf u_n^{\parallel}$.
The offset $\phi_{nk}$ between the transmit axis and the line of sight satisfies $\cos\phi_{nk}=\mathbf u_n^{\mathsf T}\widehat{\boldsymbol\rho}_{nk}.$
The aperture center lies inside the beam when $\phi_{nk}\leq\theta_{\rm tx}$.

Even under illumination, the orientation of the aperture affects how much light reaches the detector.
In Fig.~\ref{fig:system}(c), the outward normal $\mathbf v_k$ makes an angle $\beta_{\mathrm{r},k}$ with $-z$, and its horizontal projection $\mathbf v_k^{\parallel}$ has azimuth $\alpha_{\mathrm{r},k}$.
The angle of incidence is measured relative to the direction back to the active node~\cite{soltani2019}, so we have $\cos\psi_{nk}=\mathbf v_k^{\mathsf T}(-\widehat{\boldsymbol\rho}_{nk}).$

Within the field of view of half-angle $\Psi\leq\pi/2$, the receiver has constant optical efficiency and projected area $A\cos\psi_{nk}$~\cite{kahn1997}.
Its response vanishes outside this field.
Since the aperture is small relative to both the range and the beam footprint, we treat the entire aperture as illuminated whenever its center lies inside the beam.
With $\mathbf 1\{\cdot\}$ denoting the indicator function, the mean received power is
\begin{equation}
 \begin{aligned}
 P_{\mathrm{r},nk}={}&P^{\rm align}_{\mathrm{r},nk}\cos\psi_{nk}\times\mathbf 1\{\phi_{nk}\le\theta_{\rm tx}\}\,
 \mathbf 1\{\psi_{nk}\le\Psi\}.
 \end{aligned}
 \label{eq:water}
\end{equation}

\subsection{Outage Probability and Problem Formulation}

For the scheduled follower, let $P_{\mathrm{r},k}$ denote~\eqref{eq:water} at $n=n_k$.
An outage occurs when this mean power falls below the sensitivity $P_{\rm sen}$ required for the specified modulation, rate, and target bit error rate.
Averaging over follower position and the pointing errors yields
\begin{equation}
 P_{\rm out}(N,\theta_{\rm tx})=
 \Pr\!\left\{P_{\mathrm{r},k}<P_{\rm sen}\right\}.
 \label{eq:outage}
\end{equation}
Since the optimal beamwidth depends on the deployment, we jointly select the node count from a finite set $\mathcal N$ and the common transmit half-angle from the admissible set $\Theta$ to minimize outage,
\begin{equation}
 (N^\star,\theta_{\rm tx}^\star)\in
 \underset{(N,\theta)\in\mathcal N\times\Theta}{\arg\min}
 P_{\rm out}(N,\theta).
 \label{eq:design}
\end{equation}

\section{Outage Probability, Beamwidth, and Node Deployment}
\label{sec:analysis}

\subsection{Outage Probability Under Nearest-Node Activation}

For a follower at $\mathbf q=(x,y,z)^{\mathsf T}$, let $n$ be the nearest node in~\eqref{eq:select-near}.
The underwater path has length $d_n=d_{nk}$ and elevation $g_n=\arcsin(z/d_n)$.
With the path fixed, reception depends on the pointing errors at both ends.
We abbreviate $\phi_{nk}$, $\psi_{nk}$, and $\theta_{\rm tx}$ as $\phi$, $\psi$, and $\theta$, respectively.

The beam illuminates the aperture if $\phi\le\theta$.
For reception to succeed, the light must also arrive within the field of view and deliver enough power through the projected aperture.
By~\eqref{eq:water}, the latter condition is $\cos\psi\ge u_n$, where $u_n(\mathbf q,\theta)=\frac{P_{\rm sen}}{P^{\rm align}_{\mathrm{r},nk}} .$
When $u_n\le\cos\Psi$, the receiver can tolerate any incidence angle within its field of view.
As the aligned power falls toward sensitivity, the admissible angle narrows to $\arccos u_n$.
Once $u_n>1$, even perfect alignment leaves too little power.

Let $F_\delta(t\mid g)$ be the probability that an optical axis lies within angle $t$ of its intended direction at absolute elevation $g$, with per-axis error bound $0\le\delta\le\pi/2$.
By symmetry, \eqref{pf:cdf} applies at either terminal for $\delta>0$. For $\delta=0$, $F_0(t\mid g)=1$ for $t\geq0$.
The probability of successful reception given illumination is
\begin{equation}
 p_{\rm r}(u\mid g)=
 \begin{cases}
 F_{\delta_{\rm r}}(\Psi\mid g), & 0\le u\le\cos\Psi,\\
 F_{\delta_{\rm r}}(\arccos u\mid g), & \cos\Psi<u\le1,\\
 0, & u>1 .
 \end{cases}
 \label{ana:receive}
\end{equation}
At the transmitter, the probability of illumination is $F_{\delta_{\rm t}}(\theta\mid g_n)$.
Since the pointing errors at the two terminals are independent given $\mathbf q$, the outage probability at that position is
\begin{equation}
 p_n(\mathbf q;\theta)=
 1-F_{\delta_{\rm t}}(\theta\mid g_n)\,p_{\rm r}(u_n\mid g_n).
 \label{ana:conditional}
\end{equation}

Nearest-node activation gives a useful symmetry when we average~\eqref{ana:conditional} over the formation.
The leader switches nodes at the midpoint of each spacing.
An interior node thus serves twice the longitudinal extent of an end node, yet the distance $|x-s_n|$ is uniform on $[0,\Delta/2]$ in both cases.
The distributions of $|y|$ and $z$ are also independent of the active node.
Consequently, the underwater range $d_n$ and absolute elevation $g_n$ have the same joint distribution for every active node.
At a given elevation, the distributions of the pointing offsets at the two terminals do not depend on the node index either.

It therefore suffices to evaluate one received-power distribution.
Let $F_{\rm cell}(p;N,\theta)$ denote the probability of receiving less than $p>0$ between the entrance node and the first midpoint.
Writing $p_1(\mathbf q;\theta,p)$ for~\eqref{ana:conditional} at node 1 with sensitivity $p$ gives
\begin{equation}
\begin{aligned}
 &F_{\rm cell}(p;N,\theta)\!=\!\frac{2}{\Delta WH}\int_0^{\Delta/2}\!\int_0^W\!\int_0^H\!
 p_1(\mathbf q;\theta,p)\,\mathrm dz\,\mathrm dy\,\mathrm dx .
\end{aligned}
 \label{ana:near-cell}
\end{equation}
For the same relative geometry and pointing offsets, the received power from node $n$ is $P_{\mathrm{tx},n}/P_{\mathrm{tx},1}$ times that from node 1.
We can thus account for all losses upstream of node $n$ by evaluating this distribution at the effective threshold
\begin{equation}
 p_n^{\rm eff}
 =P_{\rm sen}\frac{P_{\mathrm{tx},1}}{P_{\mathrm{tx},n}}
 =P_{\rm sen}10^{(n-1)(\alpha_f\Delta+\ell)/10}.
 \label{ana:feeder-ratio}
\end{equation}
Each additional fiber segment and upstream switch raise this threshold by $\alpha_f\Delta+\ell$~dB.
The outage probability conditional on the active node follows directly as
\begin{equation}
 \Pr\{P_{\mathrm{r},k}<P_{\rm sen}\mid n_k=n\}
 =F_{\rm cell}(p_n^{\rm eff};N,\theta).
 \label{ana:near-threshold}
\end{equation}
Since the follower is uniform along the track, the activation probability $p_{n,N}$ equals the fraction of the track served by node $n$.
Each end node serves half a spacing and has probability $1/[2(N-1)]$.
Each interior node serves a full spacing and has probability $1/(N-1)$.
\begin{proposition}[Outage probability under nearest-GPA activation]\label{prop:outage}
For $N\ge2$ equally spaced GPAs and a uniformly distributed follower, averaging the conditional outage probabilities in~\eqref{ana:near-threshold} over the active node gives
\begin{equation}
 P_{\rm out}(N,\theta)=\sum_{n=1}^{N}p_{n,N}
 F_{\rm cell}(p_n^{\rm eff};N,\theta).
 \label{ana:near}
\end{equation}
\end{proposition}
\begin{proof}
Please see part~\ref{app:angle} of the Appendix.
\end{proof}
For fixed $N$ and $\theta$, we compute $F_{\rm cell}$ by the two-dimensional integration in~\eqref{pf:cell-reduction}.
The node index enters~\eqref{ana:near} through the weights and the thresholds $p_n^{\rm eff}$.
If the fiber and switches are lossless, all thresholds equal $P_{\rm sen}$ and the weighted sum reduces to $F_{\rm cell}(P_{\rm sen};N,\theta)$.

\noindent\textit{Remark (Fixed emission position).}
For a single transmitter at $(s,0,0)$, let $p_{\rm fix}(\mathbf q;s,\theta)$ denote~\eqref{ana:conditional} evaluated with $s_n=s$ and $P_{\mathrm{tx},n}=\eta_{\rm t}P_0 10^{-\alpha_f s/10}$, since there are no upstream switches.
Averaging over the formation gives
\begin{align}
    P_{\rm fix}(s,\theta)=\frac{1}{2LWH}
 \int_{\mathcal Q}p_{\rm fix}(\mathbf q;s,\theta)\,\mathrm d\mathbf q.
\end{align}
Direct transmission from the leader corresponds to $s=0$.
For the dedicated fiber, we first minimize $P_{\rm fix}(s,\theta)$ jointly over $s\in[0,L]$ and $\theta\in\Theta$.
We then hold the resulting outlet position fixed when comparing beamwidths.

\subsection{Minimum Launch Power for Zero Outage}
\label{sec:zero}

By~\eqref{ana:feeder-ratio}, the last node has the highest effective threshold and its weight in~\eqref{ana:near} is positive.
Hence outage vanishes precisely when $F_{\rm cell}(p_N^{\rm eff};N,\theta)=0$.
We can determine the required launch power by examining just the half-spacing served by node $N$.

Zero outage requires the beam to illuminate the aperture and the incident light to fall within the receiver field of view for all admissible pointing errors.
If the azimuth and elevation errors each have magnitude at most $\delta$, the maximum deviation from the intended direction is
\begin{equation}
 \omega_{\max}(\delta)=2\arccos\!\left(\cos^2\frac{\delta}{2}\right).
 \label{ana:support}
\end{equation}
Accordingly, the receiver needs $\Psi\ge\omega_{\max}(\delta_{\rm r})$, and the narrowest transmit beam that covers all pointing offsets has half-angle
\begin{equation}
 \theta_{\rm cov}=\omega_{\max}(\delta_{\rm t}).
 \label{ana:coverage}
\end{equation}
We call $\theta_{\rm cov}$ the full-coverage half-angle.
If the receiver field of view is sufficient and the transmitter can set $\theta_{\rm cov}$, this half-angle minimizes the launch power required for zero outage.
A wider beam would spread the light farther without illuminating any additional receiver.

The weakest link at full coverage depends on both range and elevation.
A longer path attenuates the beam, while the elevation determines the smallest projected aperture.
At elevation $g$, the largest receive offset gives
\begin{equation}
 \cos\psi_{\rm worst}(g)
 =\cos\delta_{\rm r}-(1-\cos\delta_{\rm r})\cos g\cos(g-\delta_{\rm r}).
\label{ana:worst-cos}
\end{equation}
The longest path need not give the smallest projected aperture.
Under the assumptions of Proposition~\ref{prop:zero}, the power required to offset propagation loss increases toward the far corner even after accounting for the change in projected aperture (Appendix, part~\ref{app:zero}).

\begin{proposition}[Minimum launch power]\label{prop:zero}
Suppose $0<\theta_{\rm cov}\le\pi/2$ is available, $0\le\delta_{\rm r}\le\pi/4$, and $\Psi\ge\omega_{\max}(\delta_{\rm r})$.
For a follower served by the last node, the required launch power approaches its supremum as $x$ decreases to $(s_{N-1}+s_N)/2$ from above, $|y|\to W$, and $z\to H$.
The limiting range and elevation are
\begin{equation}
 d_{\max}(N)=\sqrt{W^2+H^2+\frac{L^2}{4(N-1)^2}},
 \label{ana:dmax}
\end{equation}
\begin{equation}
 g_{\rm edge}(N)=\arcsin\!\left(\frac{H}{d_{\max}(N)}\right).
 \label{ana:gedge}
\end{equation}
The minimum launch power that permits zero outage is
\begin{equation}
\begin{aligned}
 &P_0^{\rm zero}(N)
 =\frac{2\pi(1-\cos\theta_{\rm cov})P_{\rm sen}}
 {\eta_{\rm t}\eta_{\rm r}A}\\
 &{}\times\frac{d_{\max}^2(N)e^{c_wd_{\max}(N)}}
 {\cos\psi_{\rm worst}(g_{\rm edge}(N))}\times 10^{[\alpha_f L+(N-1)\ell]/10}.
\end{aligned}
 \label{ana:zero}
\end{equation}
\end{proposition}
\begin{proof}
Please see part~\ref{app:zero} of the Appendix.
\end{proof}

In~\eqref{ana:zero}, closer spacing reduces $d_{\max}(N)$, but each additional switch increases the loss to the last node.
For discrete tuning, replace $\theta_{\rm cov}$ in this expression by the smallest available half-angle that covers all transmit offsets.
If no such angle exists or the field of view excludes some receive offsets, outage persists at any launch power.

\subsection{Optimal Transmit Half-Angle}
\label{sec:angle}

Below the threshold in~\eqref{ana:zero}, full coverage leaves some receivers with too little power.
Narrowing the beam concentrates the light but may exclude other receivers.
To see which links benefit, consider a follower with $\psi\le\Psi$.
By~\eqref{eq:water}, reception succeeds precisely when 
\begin{equation}
 2\pi(1-\cos\phi)\ \le\ \Omega_{\rm t}\ \le\
 \frac{\eta_{\rm r}A P_{\mathrm{tx},n} e^{-c_wd_n}\cos\psi}
 {P_{\rm sen}d_n^2}.
 \label{ana:width-margin}
\end{equation}
The lower bound ensures that the beam illuminates the aperture.
The upper bound ensures that the received power meets sensitivity.
Under the conditions of Proposition~\ref{prop:zero}, taking the largest lower bound and the smallest upper bound over the formation gives the exact condition for zero outage at an admissible angle,
\begin{equation}
 1\le \frac{1-\cos\theta}{1-\cos\theta_{\rm cov}}
 \le \frac{P_0}{P_0^{\rm zero}(N)} .
 \label{ana:all-zero}
\end{equation}
Below threshold, the two requirements conflict.
Equating the middle and right terms still gives a useful limit, namely the widest beam for which every illuminated receiver collects enough power,
\begin{equation}
 \theta_{\rm safe}(N)=\arccos\!\left[
 1-\frac{P_0}{P_0^{\rm zero}(N)}
 (1-\cos\theta_{\rm cov})\right].
 \label{ana:safe-angle}
\end{equation}
Up to $\theta_{\rm safe}(N)$, a wider beam can reach additional receivers without driving any illuminated receiver below sensitivity.
For $\theta\ge\theta_{\rm cov}$, every receiver is already illuminated, so widening the beam only lowers the received power.
We denote an optimal half-angle for this layout by $\theta_N^\star$.

\begin{proposition}[Optimal transmit half-angle]\label{prop:beam}
Assume the conditions of Proposition~\ref{prop:zero}.
If $P_0\ge P_0^{\rm zero}(N)$, the narrowest beam that minimizes outage has half-angle $\theta_{\rm cov}$.
If $0<P_0<P_0^{\rm zero}(N)$ and the transmitter can tune continuously over $[\theta_{\rm safe}(N),\theta_{\rm cov}]$, every optimum lies strictly between the two bounds,
\begin{equation}
 \theta_{\rm safe}(N)<\theta_N^\star<\theta_{\rm cov}.
 \label{ana:angle-bounds}
\end{equation}
\end{proposition}
\begin{proof}
Please see part~\ref{app:beam} of the Appendix.
\end{proof}

Equation~\eqref{ana:receive} locates the links that can lose reception as the beam widens.
The admissible incidence angle shrinks only where $\cos\Psi<u_n<1$.
Near the fiber entrance, the received power may exceed the sensitivity threshold throughout the receiver field of view.
Farther along the fiber, the additional attenuation may restrict successful reception to a smaller range of incidence angles.

At a regular interior optimum, the marginal gain in reception probability from wider illumination equals the marginal loss due to reduced received power, averaged over the formation.
For positive error bounds at both ends, let $f_\delta(t\mid g)$ denote the density in~\eqref{pf:angular-density}.
Differentiating~\eqref{ana:conditional} as in part~\ref{app:beam} of the Appendix gives, at $\theta=\theta_N^\star$,
\begin{equation}
\begin{aligned}
 &\int_{\mathcal Q}
 f_{\delta_{\rm t}}(\theta\mid g_n)\,
 p_{\rm r}(u_n\mid g_n)\,\mathrm d\mathbf q=\cot(\theta/2)\times
\\
 &\int_{\substack{\mathbf q\in\mathcal Q\\ \cos\Psi<u_n<1}}
 F_{\delta_{\rm t}}(\theta\mid g_n)\times f_{\delta_{\rm r}}(\arccos u_n\mid g_n)
          \frac{u_n}{\sqrt{1-u_n^2}}\,\mathrm d\mathbf q .
\end{aligned}
\label{ana:marginal}
\end{equation}
Here $n$ is the nearest node at $\mathbf q$ and $u_n=u_n(\mathbf q,\theta)$.
Regularity means that the outage derivative exists and equals the average conditional derivative.
After division by the formation volume, the left side gives the marginal gain in reception probability from improved illumination.
The right side gives the marginal loss due to the reduction in received power.
As the launch power approaches~\eqref{ana:zero} from below, only a small set of positions and receive orientations near the worst case can still benefit from narrowing the beam.
The resulting loss of illumination, however, can affect followers even close to a node.

To quantify this effect, let $\varepsilon=1-P_0/P_0^{\rm zero}(N)$ denote the fraction by which the launch power falls short of the zero-outage threshold.
By~\eqref{ana:safe-angle}, the gap between the bounds in Proposition~\ref{prop:beam} shrinks in proportion to $\varepsilon$ as $\varepsilon\to0^+$.
The optimum approaches the upper bound faster.

\begin{corollary}\label{cor:limit}
Fix $N$ and assume continuous beam tuning, $\delta_{\rm r}>0$, and the conditions of Proposition~\ref{prop:beam}.
For all sufficiently small $\varepsilon>0$, the gap between the full-coverage and optimal half-angles satisfies
\begin{equation}
 c_1\varepsilon^{8/3}\le
 \theta_{\rm cov}-\theta_N^\star
 \le c_2\varepsilon^{8/3}.
 \label{ana:gap}
\end{equation}
Here $c_1$ and $c_2$ are positive constants independent of $\varepsilon$.
For some constant $C_N>0$ independent of $\varepsilon$, the corresponding outage probabilities satisfy
\begin{equation}
 \lim_{\varepsilon\to0^+}
 \frac{P_{\rm out}(N,\theta_N^\star)}{\varepsilon^5}=C_N,
 \label{ana:fifth}
\end{equation}
\begin{equation}
 \lim_{\varepsilon\to0^+}
 \frac{P_{\rm out}(N,\theta_{\rm cov})}
 {P_{\rm out}(N,\theta_N^\star)}=1.
 \label{ana:ratio}
\end{equation}
\end{corollary}
\begin{proof}
Please see part~\ref{app:limit} of the Appendix.
\end{proof}

Near the threshold, the minimum outage probability decreases in proportion to the fifth power of the relative power deficit.
Equation~\eqref{ana:ratio} shows that the relative increase in outage from using $\theta_{\rm cov}$ instead of the optimal half-angle tends to zero.
Near the threshold, the leader can therefore set the beamwidth directly from the transmit pointing error bound without numerically optimizing the half-angle.

\subsection{Optimal Number of Emission Nodes}
\label{sec:count}

Changing $N$ changes both the underwater range and the power reaching each node.
For fixed $L$ and $\ell$, we compare layouts at their respective optimal half-angles,
\begin{equation}
 \theta_N^\star\in\underset{\theta\in\Theta}{\arg\min}\;
 P_{\rm out}(N,\theta).
 \label{ana:best-angle}
\end{equation}
For continuous tuning below threshold, Proposition~\ref{prop:beam} restricts the search to~\eqref{ana:angle-bounds} under its stated conditions.
Equation~\eqref{ana:marginal} identifies regular stationary points.
Discrete angles can be compared directly.
The interval bound in part~\ref{app:beam} of the Appendix can narrow either search.

Substituting each $\theta_N^\star$ into~\eqref{ana:near} reduces the joint design in~\eqref{eq:design} to a comparison of integer counts.
Using~\eqref{ana:feeder-ratio} and $\Delta=L/(N-1)$ gives
\begin{equation}
\begin{aligned}
 &N^\star(L,\ell)\in\underset{N\in\mathcal N}{\arg\min}\;
 \sum_{n=1}^{N} p_{n,N} \\
 &\quad{}\times F_{\rm cell}\!\left(
 P_{\rm sen}10^{\frac{n-1}{10}
 (\alpha_f\frac{L}{N-1}+\ell)};N,\theta_N^\star\right).
\end{aligned}
\label{ana:best-count}
\end{equation}
The leader uses $\theta_{\rm tx}^\star=\theta_{N^\star}^\star$ at all installed nodes.
If several layouts tie, the one with the fewest nodes suffices.

Adding a node reduces the maximum along-track separation $L/[2(N-1)]$ in~\eqref{ana:near-cell}.
It also increases the loss to the last node, $\alpha_f L+(N-1)\ell$, by $\ell$.
If the available angles form a finite grid or a compact interval, the minimum outage for each layout is continuous in $L$ and $\ell$.
At a boundary where the optimum changes from $N$ to $N+1$ nodes, the two layouts must therefore give the same outage,
\begin{equation}
 P_{\rm out}(N+1,\theta_{N+1}^\star)
 =P_{\rm out}(N,\theta_N^\star).
 \label{ana:cross}
\end{equation}
A crossing in~\eqref{ana:cross} separates optimal layouts only if both also minimize~\eqref{ana:best-count}.
To see which layout benefits more from lower switch loss, first differentiate~\eqref{ana:feeder-ratio} at fixed $N$ and $\theta$,
\begin{equation}
 \frac{\partial p_n^{\rm eff}}{\partial\ell}
 =\frac{\ln 10}{10}(n-1)p_n^{\rm eff}.
\end{equation}
Substituting into~\eqref{ana:near} yields, wherever differentiable,
\begin{equation}
\begin{aligned}
 &\frac{\partial P_{\rm out}(N,\theta)}{\partial\ell}=\frac{\ln 10}{10}\sum_{n=1}^{N}
 p_{n,N}(n-1)p_n^{\rm eff}\,
 F'_{\rm cell}(p_n^{\rm eff};N,\theta).
\end{aligned}
\label{ana:switch-sensitivity}
\end{equation}
Here $F'_{\rm cell}$ is the density of the received power at a positive threshold for node 1.
The contribution of node $n$ depends on how often it is active, how many switches precede it, and how often its received power is close to sensitivity.

Suppose that the optimal half-angle varies differentiably with $\ell$ and remains a regular interior optimum.
By~\eqref{ana:marginal}, the partial derivative of outage with respect to the half-angle vanishes at this optimum.
It follows from the chain rule that evaluating~\eqref{ana:switch-sensitivity} at the optimal half-angle gives the derivative of the minimum outage probability with respect to $\ell$.
At a crossing with unequal slopes, a small reduction in switch loss favors the layout with the larger slope.

\begin{table}[!t]
\caption{Simulation Parameters}
\label{tab:parameters}
\centering\footnotesize
\renewcommand{\arraystretch}{1}
\begin{tabular*}{\columnwidth}{@{\extracolsep{\fill}}lcl@{}}
\toprule
Parameter & Symbol & Value \\
\midrule
Fiber length & $L$ & $100$ m \\
Cross-track half-width & $W$ & $30$ m \\
Vertical extent & $H$ & $30$ m \\
Number of emission nodes & $N$ & $2$--$101$ \\
Transmit half-angle & $\theta_{\rm tx}$ & $0.1^\circ$--$90^\circ$ \\
Optical wavelength & $\lambda$ & $532$ nm \\
Launch power & $P_0$ & $2$ W \\
Fiber attenuation & $\alpha_f$ & $0.030$ dB/m \\
Loss per upstream switch & $\ell$ & $0.30$ dB \\
Emission efficiency & $\eta_{\rm t}$ & $0.65$ \\
Water extinction coefficient & $c_w$ & $0.056$ m$^{-1}$ \\
Receive aperture diameter & $D$ & $50$ mm \\
Receive efficiency & $\eta_{\rm r}$ & $0.80$ \\
Field-of-view half-angle & $\Psi$ & $60^\circ$ \\
Receiver sensitivity & $P_{\rm sen}$ & $-40$ dBm \\
Transmit pointing error bound & $\delta_{\rm t}$ & $20^\circ$ \\
Receive pointing error bound & $\delta_{\rm r}$ & $10^\circ$ \\
\bottomrule
\end{tabular*}
\end{table}

\setlength{\textfloatsep}{16pt plus 5pt minus 4pt}
\begin{figure}[!t]
\centering
\includegraphics[width=0.85\columnwidth]{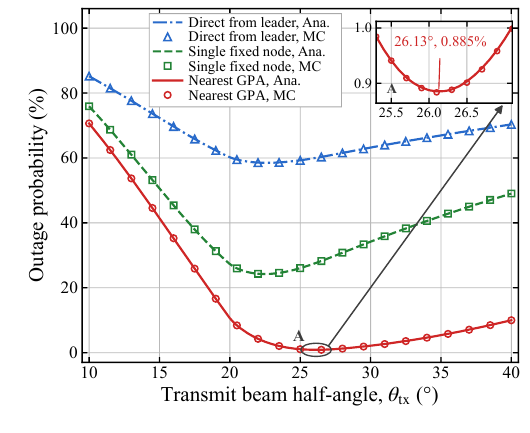}
\caption{Outage versus transmit half-angle for direct transmission, a fixed fiber outlet, and nearest-GPA activation with five nodes.
The inset shows the minimum outage probability for the GPA system when the transmit half-angle is continuously adjustable.}
\label{fig:near-benchmark}
\end{figure}

\setcounter{dbltopnumber}{1}
\begin{figure}[!t]
\centering
\includegraphics[width=.9\columnwidth]{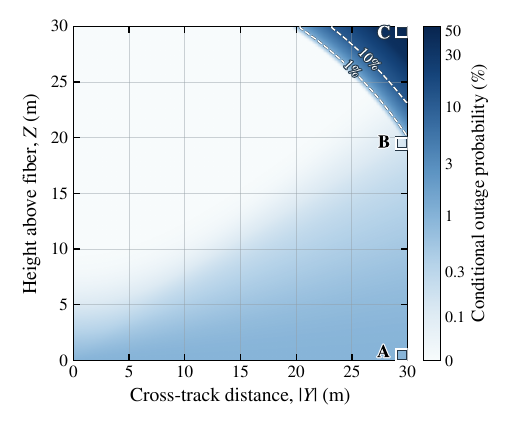}
\caption{Outage probability at cross-track distance $|Y|=|y_k|$ and height $Z=z_k$ for five GPAs and $\theta_{\rm tx}=26.1^\circ$.
Each value is averaged over the along-track position and the pointing errors.
The three squares A--C each cover $1\,\mathrm{m}\times1\,\mathrm{m}$.}
\label{fig:spatial}
\end{figure}

\begin{figure}[!t]
\centering
\subfloat[Outage at the full-coverage half-angle.\label{fig:power-outage}]{%
 \includegraphics[width=.85\columnwidth]{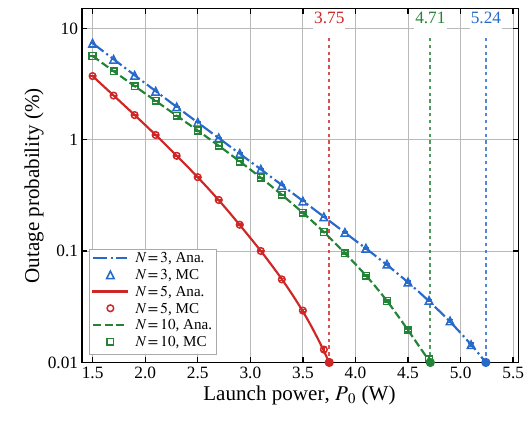}}\par\medskip
\subfloat[Optimal half-angle and its bounds for five nodes.\label{fig:power-angle}]{%
 \includegraphics[width=.85\columnwidth]{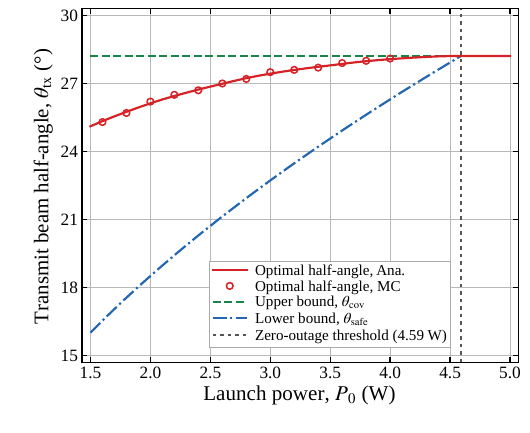}}
\caption{Effect of launch power.
The vertical lines indicate where outage reaches $0.01\%$ in (a) and where zero outage first becomes possible in (b).
Error bars in (a) give pointwise $95\%$ binomial confidence intervals.}

\label{fig:power-design}
\end{figure}

\begin{figure}[!t]
\centering
\subfloat[Outage with the best half-angle for each node count.\label{fig:aperture-nodes}]{%
  \includegraphics[width=.85\columnwidth]{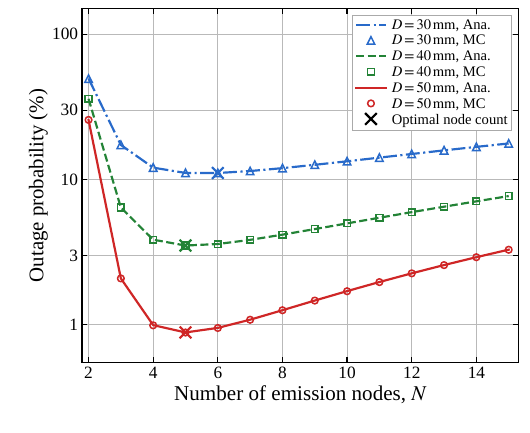}}\par\medskip
\subfloat[Outage versus transmit half-angle.\label{fig:aperture-angle}]{%
  \includegraphics[width=.85\columnwidth]{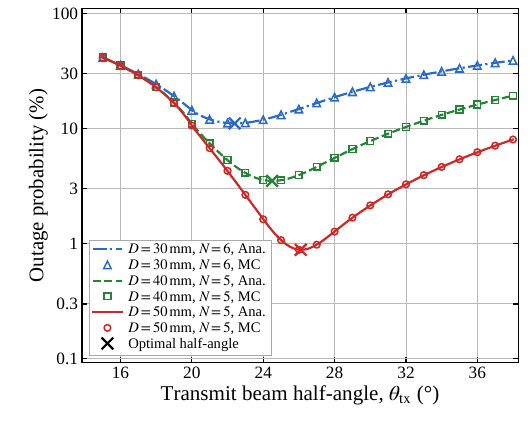}}
\caption{Effect of receive aperture diameter on node count and beamwidth.
Each curve in (b) uses the node count selected in (a) for that diameter.}
\label{fig:aperture}
\end{figure}

\begin{figure}[!t]
\centering
\subfloat[Minimum outage versus node count at $\ell=0.30$~dB.\label{fig:length}]{%
 \includegraphics[width=.85\columnwidth]{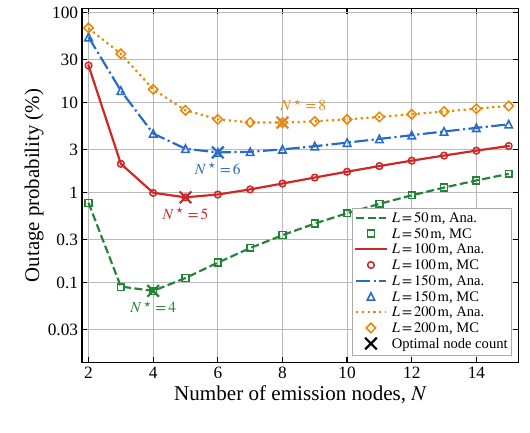}}\par\medskip
\subfloat[Optimal number of nodes from~\eqref{ana:best-count}.\label{fig:loss-design}]{%
 \includegraphics[width=.85\columnwidth]{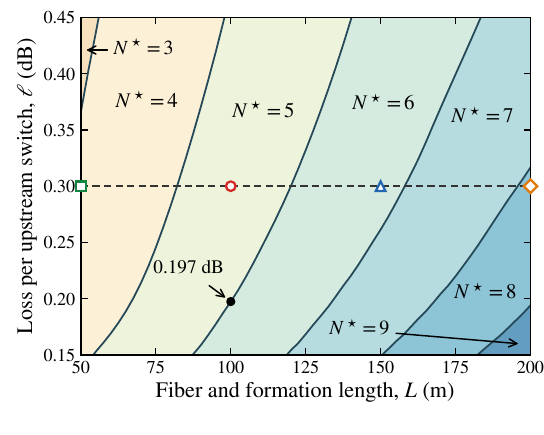}}
\caption{Node deployment for $2\le N\le15$.
The four markers at $\ell=0.30$~dB in (b) correspond to the minima in (a).
The black dot marks the point where five and six nodes give the same minimum outage.}
\label{fig:deployment}
\end{figure}

\begin{figure*}[!t]
\centering
\includegraphics[width=.95\textwidth]{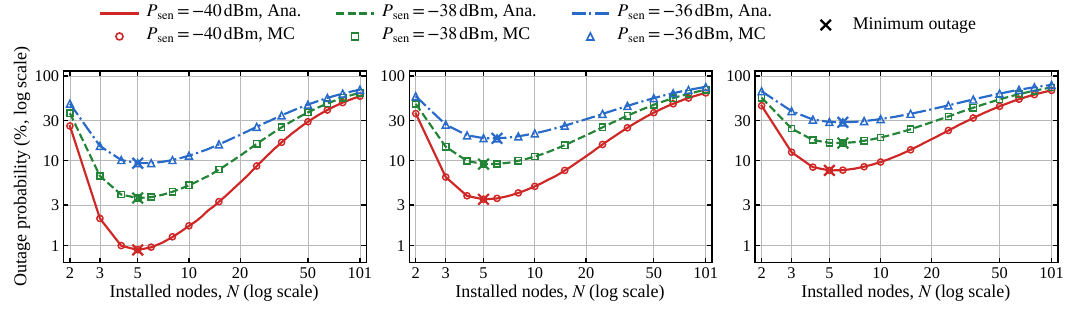}
\par\vspace{-11pt}\noindent\makebox[\textwidth][l]{%
\hspace*{.065\textwidth}%
\subfloat[$(\delta_{\rm t},\delta_{\rm r})=(20^\circ,10^\circ)$.\label{fig:sensitivity-a}]{\makebox[.270\textwidth]{}}\hspace*{.052\textwidth}%
\subfloat[$(\delta_{\rm t},\delta_{\rm r})=(25^\circ,15^\circ)$.\label{fig:sensitivity-b}]{\makebox[.270\textwidth]{}}\hspace*{.052\textwidth}%
\subfloat[$(\delta_{\rm t},\delta_{\rm r})=(30^\circ,20^\circ)$.\label{fig:sensitivity-c}]{\makebox[.270\textwidth]{}}\hfill}
\par\vspace{7pt}\noindent
\includegraphics[width=.95\textwidth]{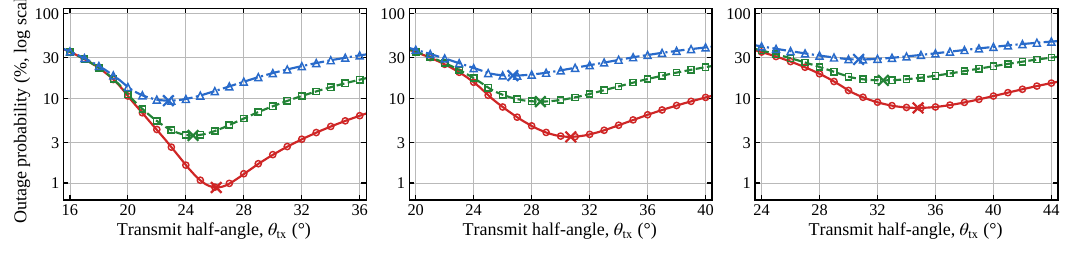}
\par\vspace{-11pt}\noindent\makebox[\textwidth][l]{%
\hspace*{.065\textwidth}%
\subfloat[$(\delta_{\rm t},\delta_{\rm r})=(20^\circ,10^\circ)$.\label{fig:sensitivity-d}]{\makebox[.270\textwidth]{}}\hspace*{.052\textwidth}%
\subfloat[$(\delta_{\rm t},\delta_{\rm r})=(25^\circ,15^\circ)$.\label{fig:sensitivity-e}]{\makebox[.270\textwidth]{}}\hspace*{.052\textwidth}%
\subfloat[$(\delta_{\rm t},\delta_{\rm r})=(30^\circ,20^\circ)$.\label{fig:sensitivity-f}]{\makebox[.270\textwidth]{}}\hfill}
\caption{Effect of pointing errors and receiver sensitivity.
In (a)--(c), the half-angle is optimized for each node count.
In (d)--(f), the count is fixed at $N=5$.
Crosses mark the minimum on each curve.}
\label{fig:sensitivity}
\end{figure*}

\section{Numerical Results and Discussion}
\label{sec:numerics}

Unless stated otherwise, we use the settings in Table~\ref{tab:parameters} for pure seawater at $532$~nm~\cite{spagnolo2020}.
We take the upper end of the reported fiber attenuation range~\cite{glo2024}.
Measurements of green laser output~\cite{yang2020ppln}, collection optics~\cite{oubei2015}, and receiver sensitivity~\cite{fei2022} guide the link budget.
The Monte Carlo (MC) results agree closely with the analysis (Ana.).
We use 8 to 20 million independent trials per configuration, sampling the follower position and the pointing errors at both terminals.
For the GPA system, we first select the nearest node.
We then construct the optical axes and count an outage if the power in~\eqref{eq:water} falls below sensitivity.
We use the same samples for all half-angles in each layout.
If several angles on the $0.1^\circ$ grid give the same minimum outage, we select the smallest.

\subsection{Effect of Node Selection}

Fig.~\ref{fig:near-benchmark} compares three transmission schemes, all of which can steer the beam toward the scheduled follower.
For all three schemes, outage first decreases and then increases with the transmit half-angle.
Widening the beam initially improves tolerance to pointing errors.
Beyond the optimum, more links fail because of insufficient power than are recovered through improved illumination.
With the transmitter mounted on the leader~\cite{weng2023}, the minimum outage is $58.50\%$.
For the dedicated fiber~\cite{xu2017}, joint optimization of the outlet position and transmit half-angle gives a minimum outage probability of $24.23\%$.
The fixed-outlet curve uses this optimal position, $45.1$~m from the fiber entrance, at every half-angle.
The along-track separation can therefore reach $54.9$~m at the far end of the formation.
In the GPA system, the five nodes are $25$~m apart, so the along-track distance from a follower to the nearest node is at most $12.5$~m.
The minimum outage probability in this case is $0.885\%$.

The three curves use the same pointing error bounds, yet the minimum for the GPA system occurs at a wider half-angle ($26.13^\circ$ in the inset) than for direct transmission ($22.63^\circ$) or the fixed outlet ($22.48^\circ$).
Selecting a nearby node reduces both the spreading and extinction losses in~\eqref{eq:aligned-power}.
The leader can thus widen the beam to accommodate pointing errors and still deliver sufficient power to more receivers.

The effect of height depends on how far the follower is from the fiber in the cross-track direction (Fig.~\ref{fig:spatial}).
For a fixed horizontal offset, the underwater path lengthens and the line of sight becomes steeper as the follower rises.
By~\eqref{pf:cos}, a given azimuth error then generally causes a smaller angular offset.
Close to the fiber track, most receivers still collect sufficient power when illuminated, so the lower probability of missing the receiver generally reduces outage as height increases.

Near the lateral edge of the formation, outage initially follows the same trend.
The mean falls from about $0.97\%$ in region A to $0.16\%$ in region B.
Farther up, outage rises sharply as the underwater path lengthens.
In region C, even perfect alignment leaves the received power below sensitivity whenever the fourth or fifth node is active.

\subsection{Launch Power and Optimal Beamwidth}
\label{sec:verification}

To isolate the effect of insufficient received power in Fig.~\ref{fig:power-design}(a), we set the half-angle to $\theta_{\rm cov}$ from~\eqref{ana:coverage}.
The beam then covers the receiver for every admissible transmit error, and the specified field of view accommodates every admissible receive error.
Reading the curves at $0.01\%$ outage gives a required launch power of $5.24$~W for three nodes and $3.75$~W for five nodes.
With ten nodes, the required power rises to $4.71$~W.

Equation~\eqref{ana:dmax} explains why the shorter spacing eventually provides little benefit.
Adding nodes reduces only the along-track component of the maximum underwater range.
Once this component is small relative to the width and height of the formation, the reduction in propagation loss is limited.
For example, increasing the number of nodes from five to ten reduces spreading and extinction losses along the longest path by about $0.64$~dB.
The additional switches introduce $1.50$~dB of loss at the last node.
For the layout with five nodes, guaranteeing reception throughout the formation requires $4.59$~W by~\eqref{ana:zero}, about $22\%$ more than the power required for $0.01\%$ outage.

Fig.~\ref{fig:power-design}(b) shows the optimal half-angle and its bounds for the layout with five nodes.
When power is limited, a beam wide enough to accommodate all possible pointing errors leaves some receivers with insufficient power.
Narrowing the beam increases the power at illuminated receivers but also increases the probability of missing the aperture.
At $2$~W, for instance, narrowing the beam from $\theta_{\rm cov}=28.21^\circ$ to $26.13^\circ$ cuts outage by about one third.
At a regular interior minimum,~\eqref{ana:marginal} shows that the marginal gain in reception probability from concentrating the light equals the marginal loss from missing the aperture more often.

At higher launch powers, more receivers can tolerate a wider beam.
In Fig.~\ref{fig:power-design}(b), the optimal half-angle is already close to $\theta_{\rm cov}$ while the lower bound $\theta_{\rm safe}$ is still appreciably smaller.
The different rates in~\eqref{ana:gap} and~\eqref{ana:safe-angle} explain this separation.
As the relative power deficit $\varepsilon$ vanishes, the gap to $\theta_{\rm cov}$ is of order $\varepsilon^{8/3}$ for the optimum and of order $\varepsilon$ for the lower bound.
The leader can therefore use the pointing error bound in~\eqref{ana:coverage} to set the half-angle near the threshold.
The relative outage penalty tends to zero by~\eqref{ana:ratio}.
At the threshold itself, both bounds equal $\theta_{\rm cov}$ and this setting guarantees reception.

\subsection{Node Deployment and Beam Adjustment}
Unless otherwise stated, we select the transmit half-angle and node count in Figs.~\ref{fig:aperture}--\ref{fig:sensitivity} according to~\eqref{ana:best-angle} and~\eqref{ana:best-count}, respectively.
Fig.~\ref{fig:aperture}(a) shows that outage first decreases and then increases with the count for all three aperture diameters.
Even after beamwidth optimization, the additional switch losses eventually outweigh the benefit of shorter underwater paths.
As shown in~\eqref{eq:aligned-power}, the received optical power scales with the square of the aperture diameter, all else being equal. A larger aperture can therefore accommodate longer underwater paths, reducing the need for closely spaced emission nodes.
In this example, increasing the diameter from $30$ to $50$~mm substantially reduces the minimum outage, although the optimal number of nodes changes only from six to five.

Fig.~\ref{fig:aperture}(b) shows the outage curves for the optimal number of nodes at each aperture diameter.
At small half-angles, the curves nearly coincide because most outages occur when the beam misses the aperture center.
Under the illumination model in~\eqref{eq:water}, increasing the aperture diameter cannot prevent these outages.
As the beam widens, insufficient received power accounts for a larger share of outages, and the curves separate.
A larger aperture raises the upper limit on beam solid angle in~\eqref{ana:width-margin}, allowing the leader to widen the beam further and accommodate larger pointing errors.
For apertures of $40$ and $50$~mm, the same five nodes minimize outage.
The minima occur at $24.5^\circ$ and $26.1^\circ$, respectively.

In Fig.~\ref{fig:deployment}(a), the optimal number of nodes increases less than proportionally with formation length over the range considered.
The optimum shifts from four nodes at $L=50$~m to eight at $L=200$~m.
Preserving the original spacing over $200$~m would require thirteen nodes.
At this spacing the additional switch losses outweigh the reduction in underwater propagation loss.
The minimum outage still rises with $L$ even when we optimize both spacing and beamwidth.
Light destined for followers near the far end must travel farther in the fiber regardless of the spacing.
To maintain reliability as the formation lengthens, the leader may need more launch power or a fiber feed with lower losses.

Fig.~\ref{fig:deployment}(b) gives the optimal node count as a function of the fiber length and the loss per upstream switch.
For a given fiber length, lower switch losses generally favor denser deployments.
The boundaries between adjacent regions follow from~\eqref{ana:cross}, where two layouts attain the same minimum outage at their respective optimal half-angles.
We vary $L$ in steps of $2.5$~m and interpolate between the corresponding switch loss values.
According to~\eqref{ana:switch-sensitivity}, reducing the loss per switch has a greater effect on overall outage when downstream nodes are frequently active and their received power is often close to the sensitivity threshold.
For example, when $L=100$~m and the loss per switch is $0.30$~dB, five nodes minimize outage.
A sixth node improves reliability only when the loss per switch falls below approximately $0.197$~dB.
Close to this boundary, the two layouts give nearly the same outage probability.

Fig.~\ref{fig:sensitivity}(a)--(c) examines how changes in pointing accuracy and receiver sensitivity affect the choice of node count.
Larger pointing errors and lower receiver sensitivity both lead to a substantial increase in the minimum outage probability.
Across the nine cases, either five or six nodes minimize outage.
At $-40$~dBm, five nodes remain optimal for all three pairs of pointing error bounds.
For the formation and fiber losses considered here, the minima are also relatively flat near these counts.
This suggests that a layout chosen before deployment can remain close to optimal as tracking accuracy changes during a mission.

Fig.~\ref{fig:sensitivity}(d)--(f) compares beamwidth settings for the same five installed nodes.
Larger pointing errors favor wider beams to reduce the probability of missing the receiver.
The extent to which the beam can be widened, however, depends on the receiver sensitivity through~\eqref{ana:width-margin}.
Less sensitive receivers therefore favor narrower beams under the same pointing error bounds.
At a receiver sensitivity of $-40$~dBm, increasing $(\delta_{\rm t},\delta_{\rm r})$ from $(20^\circ,10^\circ)$ to $(30^\circ,20^\circ)$ raises outage to approximately $27\%$ if the original optimal half-angle of $26.1^\circ$ is retained.
Adjusting the half-angle to $34.8^\circ$ reduces outage to approximately $7.7\%$.
The outage probability remains above its original value of $0.885\%$.
In this case, the original layout remains optimal despite the larger pointing errors, and the reduction in outage comes entirely from adjusting the beamwidth.

\section{Conclusion}
\label{sec:conclusion}
An AUV towing a fiber equipped with optical GPAs can transmit from the node nearest each follower in the swarm.
For a fixed fiber length, closer node spacing shortens the longest underwater path but increases the number of switches that light must traverse to reach the far end of the fiber.
For equally spaced GPAs and a uniformly distributed follower, the underwater range and elevation have the same joint distribution at every active node.
This property allows us to compute outage for each layout and beamwidth from one distribution evaluated at a different power threshold for each GPA.
We derived the minimum launch power for zero outage in closed form and characterized the convergence of the optimal half-angle to the full-coverage angle as the launch power approaches this threshold from below.
By comparing layouts at their respective optimal half-angles, we identified the switch losses at which an additional node improves reliability for a given formation length.

The results suggest selecting the node layout before deployment according to the anticipated formation dimensions and the losses along the fiber, while adapting the beamwidth during operation.
In the reference formation, changes in pointing accuracy had little effect on the preferred node count but substantially affected the choice of beamwidth.
Near the minimum power required for zero outage, the full-coverage half-angle already yields nearly optimal reliability.
Future work could investigate how fiber deformation due to ocean currents and vehicle maneuvers affects node selection, beam alignment, and outage probability.

\appendix
\subsection{\texorpdfstring{Proof of Proposition~\ref*{prop:outage} (Outage Probability)}{Proof of Proposition 1 (Outage Probability)}}
\label{app:angle}

Taking the inner product of the two direction vectors in~\eqref{eq:unit-direction} eliminates the commanded azimuth at either terminal. For commanded elevation $g$ and pointing errors $(w,v)$, set $h=\cos g\cos(g+v)$.
The angular offset $\omega$ then satisfies
\begin{equation}
 \cos\omega=\cos v-(1-\cos w)h .
 \label{pf:cos}
\end{equation}
The receiver commands elevation $-g$.
Symmetry of $v$ and invariance under $(g,v)\mapsto(-g,-v)$ allow us to use the absolute elevation at both ends.

Conditioning on $v$ leaves only $\cos w$ random.
For $0<\delta\le\pi/2$, $|w|$ is uniform on $[0,\delta]$, so $\Pr(\cos w\ge c)$ is
\begin{equation}
 T_\delta(c)=
 \begin{cases}
 1, & c\le\cos\delta,\\
 \arccos(c)/\delta, & \cos\delta<c<1,\\
 0, & c\ge1.
 \end{cases}
 \label{pf:tail}
\end{equation}
For $0\le t\le\pi$ and $h\ne0$, the boundary $\omega=t$ in~\eqref{pf:cos} occurs at $\cos w=c$, where
\begin{equation}
 c=1+\frac{\cos t-\cos v}{h}.
 \label{pf:threshold}
\end{equation}
The condition for $\omega\le t$ is $\cos w\ge c$ for $h>0$, with the inequality reversed for $h<0$.
Its conditional probability given $v$ is
\begin{equation}
 H_\delta(v;t,g)=
 \begin{cases}
 T_\delta(c), & h>0,\\
 1-T_\delta(c), & h<0,\\
 \mathbf 1\{\cos v\ge\cos t\}, & h=0 .
 \end{cases}
 \label{pf:cond}
\end{equation}
Averaging over $v$ gives
\begin{equation}
 F_\delta(t\mid g)=\frac{1}{2\delta}\int_{-\delta}^{\delta}
                    H_\delta(v;t,g)\,\mathrm dv .
 \label{pf:cdf}
\end{equation}
When $g<\pi/2$, $h$ vanishes only on a set of probability zero.
Differentiating the middle branch of~\eqref{pf:tail} through~\eqref{pf:threshold} and averaging the conditional densities gives, almost everywhere,
\begin{equation}
 f_\delta(t\mid g)=\frac{\sin t}{2\delta^2}
 \int_{\{v\in[-\delta,\delta]:\,\cos\delta<c<1,\ h\ne0\}}
 \frac{\mathrm dv}{|h|\sqrt{1-c^2}} .
 \label{pf:angular-density}
\end{equation}
At $g=\pi/2$, $\omega=|v|$ is uniform on $[0,\delta]$. Perfect steering gives $\omega=0$ at every elevation.

Given $\mathbf q$, the two terminals point independently.
Applying the offset distribution at each end gives~\eqref{ana:receive} and~\eqref{ana:conditional}.
Whichever node $n$ is active, $(|x-s_n|,|y|,z)$ is uniform on $[0,\Delta/2]\times[0,W]\times[0,H]$.
By~\eqref{pf:cos} and~\eqref{eq:water}, the distribution of $P_{\mathrm{r},k}/P_{\mathrm{tx},n}$ is therefore common to all nodes.
Rescaling sensitivity for feed loss gives~\eqref{ana:near-threshold}.
Averaging over $n$ gives~\eqref{ana:near}.

A further symmetry reduces the spatial integral. At height $z$, the integrand in~\eqref{ana:near-cell} depends only on the horizontal range $r=\sqrt{x^2+y^2}$.
In the first quadrant, each side at distance $b_j<r$ excludes an arc of angle $\arccos(b_j/r)$, where $b_x=\Delta/2$ and $b_y=W$.
The arcs have disjoint interiors up to the diagonal $r_{\rm diag}=\sqrt{b_x^2+b_y^2}$.
Integrating over the remaining azimuths gives
\begin{equation}
\begin{aligned}
 F_{\rm cell}(p;N,\theta)
 &=\frac{2}{\Delta WH}\int_0^H\!\int_0^{r_{\rm diag}}\!
 p_1(r,z;\theta,p)\,r\\[-2pt]
 &\quad{}\times\left[\frac{\pi}{2}-
 \sum_{\substack{j=x,y\\ b_j<r}}\arccos(b_j/r)\right]
 \mathrm dr\,\mathrm dz .
\end{aligned}
\label{pf:cell-reduction}
\end{equation}

\subsection{\texorpdfstring{Proof of Proposition~\ref*{prop:zero} (Minimum Launch Power)}{Minimum Launch Power}}
\label{app:zero}

The largest offset determines the angular coverage required at each terminal. Substituting $h=[\cos v+\cos(2g+v)]/2\le(1+\cos v)/2$ into~\eqref{pf:cos} gives
\begin{equation}
 \cos\omega\ge 2\cos^2(w/2)\cos^2(v/2)-1.
 \label{pf:support}
\end{equation}
Equality at the largest offset occurs for $g=\delta/2$, $v=-\delta$, and $|w|=\delta$.
Near a node, every neighborhood of this elevation has positive probability, as do neighborhoods of the extreme errors.
This gives~\eqref{ana:support} and shows why both angular conditions are necessary.

The power requirement depends on the largest receive offset \emph{at the elevation of each link}.
In~\eqref{pf:cos}, the coefficients of $\cos v$ and $\sin v$ are $\sin^2g+\cos^2g\cos w>0$ and $\sin g\cos g(1-\cos w)\ge0$, respectively.
Both terms attain their minima at $v=-\delta_{\rm r}$ in the reflected coordinates of part~\ref{app:angle}.
Then $h\ge0$, so $|w|=\delta_{\rm r}$ gives~\eqref{ana:worst-cos}.
Fix the node and beamwidth.
At horizontal range $r$ and height $z$, let $d=\sqrt{r^2+z^2}$, $g=\arctan(z/r)$, and $b(g)=\cos\psi_{\rm worst}(g)$.
The launch power needed at the worst receive orientation is proportional to $d^2e^{c_wd}/b(g)$.
To locate its supremum, we show that this ratio increases separately with $r$ and $z$.

For $\delta_{\rm r}\le\pi/4$,~\eqref{ana:support} gives $b\ge\cos\omega_{\max}(\delta_{\rm r})>a$, where $a=1-\cos\delta_{\rm r}$.
By~\eqref{ana:worst-cos}, we have $b'(g)=a\sin(2g-\delta_{\rm r}).$
Over $0\le g\le\pi/2$, the slope satisfies
\begin{equation}
 -2a\cos g\le b'(g)\le 2a\sin g.
 \label{pf:slopebounds}
\end{equation}
Indeed, when $\sin(2g-\delta_{\rm r})$ is positive, it is at most $2\sin(g-\delta_{\rm r}/2)\le2\sin g$.
When it is negative, $g<\delta_{\rm r}/2$ and hence $2\cos g>1$.

For $r,z>0$, differentiating $F=\ln[d^2/b(g)]$ now gives
\begin{equation}
 rF_r=2\cos^2g+\sin g\cos g\,b'/b>0,
 \label{pf:Fr}
\end{equation}
\begin{equation}
 zF_z=2\sin^2g-\sin g\cos g\,b'/b>0.
 \label{pf:Fz}
\end{equation}
Both signs follow from~\eqref{pf:slopebounds} and $b>a$.
Extinction preserves this ordering, which extends to the axes by continuity.
The required power is therefore greatest as $r$ approaches $\sqrt{W^2+(\Delta/2)^2}$ and $z$ approaches $H$ at the last node, where feed loss is largest.
Substituting these limits into~\eqref{eq:water} at $\theta_{\rm cov}$ gives~\eqref{ana:zero}.
Any smaller power fails with positive probability on the last node's side of the midpoint, regardless of how ties are resolved.

\subsection{\texorpdfstring{Proof of Proposition~\ref*{prop:beam} (Optimal Common Half-Angle)}{Optimal Common Half-Angle}}
\label{app:beam}

At $P_0^{\rm zero}(N)$ the limiting link in part~\ref{app:zero} meets sensitivity at $\theta_{\rm cov}$.
The upper limit on beam solid angle in~\eqref{ana:width-margin} scales linearly with launch power.
Its infimum over links and orientations at power $P_0$ is therefore
\begin{equation}
 \frac{P_0}{P_0^{\rm zero}(N)}\,2\pi(1-\cos\theta_{\rm cov}).
 \label{pf:solid-limit}
\end{equation}
Outage vanishes precisely when $\theta\ge\theta_{\rm cov}$ and $\Omega_{\rm t}$ does not exceed~\eqref{pf:solid-limit}.
These inequalities give~\eqref{ana:all-zero}.

Below threshold, no beam meets both requirements.
Equating $\Omega_{\rm t}$ to~\eqref{pf:solid-limit} gives~\eqref{ana:safe-angle}.
Up to this angle, widening improves illumination without losing any link.
Beyond $\theta_{\rm cov}$, further widening reduces received power without improving illumination.
To exclude both endpoints in~\eqref{ana:angle-bounds}, we show that moving inward by a small $b>0$ improves reception at each.

When the beam widens from $\theta_{\rm safe}(N)$ by $b$, a power deficit can arise only where the required power is within $O(b)$ of its largest value.
By strict monotonicity and the positive corner derivatives in part~\ref{app:zero}, both $r$ and $z$ must lie within $O(b)$ of their upper limits.
By~\eqref{pf:cell-reduction}, $r$ and $z$ are independent and have bounded densities.
Each interval thus has probability $O(b)$, giving an upper bound of order $b^2$ on the probability of a power deficit.
The illumination gain is at least proportional to $b$.
At $g=\delta_{\rm t}/2$, errors $(w,v)=(t,-t)$ vary the offset continuously from zero to $\theta_{\rm cov}$ as $t$ increases to $\delta_{\rm t}$.
At an interior crossing of $\theta_{\rm safe}(N)$, $\partial_w\cos\phi=-\cos g\cos(g-t)\sin t\ne0$.
Changing variables from $w$ to $\phi$ gives a density bounded away from zero near the crossing, uniformly for nearby $g,v$.
These elevations and errors have positive probability.

Now narrow the beam from $\theta_{\rm cov}$ by $b$.
A missed beam requires both errors to lie within $O(b)$ of their extreme magnitudes by~\eqref{pf:support}, since both cosine factors have nonzero slope there.
Independence makes the probability of a miss $O(b^2)$.
Near the limiting corner, some receive orientations give a strict power deficit.
Along a ray to such a position, $e^{-c_wd}/d^2$ decreases from infinity and the received power crosses sensitivity with nonzero slope.
Since $\sin\theta_{\rm cov}>0$, narrowing extends the admissible range by at least a positive constant times $b$.
By continuity the same estimate holds over a set of directions and receive errors of positive probability, with any deterministic error held fixed.
The crossing lies at positive distance, so the added volume grows at least linearly in $b$.
At either endpoint, the linear gain dominates the quadratic loss.
This proves~\eqref{ana:angle-bounds}.

Inside the interval, the active node at $\mathbf q$ stays fixed as $\theta$ varies.
In~\eqref{ana:conditional}, the illumination probability has derivative $f_{\delta_{\rm t}}(\theta\mid g_n)$.
The receive probability depends on $\theta$ through~\eqref{eq:aligned-power}, which gives $ \frac{\partial u_n}{\partial\theta}=u_n\cot(\theta/2).$
For $\delta_{\rm r}>0$ and $\cos\Psi<u_n<1$, the middle branch of~\eqref{ana:receive} gives
\begin{equation}
 -\frac{\partial p_{\rm r}(u_n\mid g_n)}{\partial\theta}
 =f_{\delta_{\rm r}}(\arccos u_n\mid g_n)\,
 \frac{u_n\cot(\theta/2)}{\sqrt{1-u_n^2}} .
 \label{ana:rx-marginal}
\end{equation}

For positive error widths, the offset densities and monotone substitution in~\eqref{ana:receive} give absolute continuity of both factors on compact positive angle intervals.
Each is monotone with total variation at most one.
Fubini's theorem thus permits averaging the integrated product rule.
Almost everywhere the outage derivative equals the right side of~\eqref{ana:marginal} minus the left, divided by $2LWH$.
It vanishes at regular interior optima.

Even with perfect receive pointing, illumination boundaries have probability zero and power equals sensitivity at most once per ray for fixed errors.
Dominated convergence gives continuity of outage.
Hence the minimum is attained on the compact tuning interval.

The marginal balance need not identify a unique angle.
To compare an entire interval $[a,b]$, observe that the same node serves each position throughout.
Illumination is most likely at $b$, while an illuminated receiver collects the most power at $a$.
Thus~\eqref{ana:conditional} gives, for $\theta\in[a,b]$,
\begin{equation}
\begin{aligned}
 P_{\rm out}(N,\theta)\ge{}&1-\frac{1}{|\mathcal Q|}
 \int_{\mathcal Q} F_{\delta_{\rm t}}(b\mid g_n)\\
 &{}\times p_{\rm r}(u_n(\mathbf q,a)\mid g_n)\,\mathrm d\mathbf q .
\end{aligned}
\label{ana:interval}
\end{equation}
Here $|\mathcal Q|$ is the formation volume.
We discard an interval if the lower bound in~\eqref{ana:interval} exceeds the smallest outage probability found so far.
We bisect each remaining interval and evaluate the bound on both halves.
For a discrete set of angles, once only one candidate remains in an interval, we set both endpoints to that angle.
The bound then equals the outage probability at that angle.

\subsection{\texorpdfstring{Proof of Corollary~\ref*{cor:limit} (Approach to Full Coverage)}{Proof of Corollary 1 (Approach to Full Coverage)}}
\label{app:limit}

We first count the links that lack power at full coverage.
Equating~\eqref{eq:water} to sensitivity at $\theta_{\rm cov}$ gives the launch power $R$ required for each position and receive orientation.
Let $G(t)$ denote the probability that $1-R/P_0^{\rm zero}(N)<t$.
Then $G(\varepsilon)$ is the outage at full coverage.

For sufficiently small $t$, only the last node contributes if the feed is lossy.
With a lossless feed all nodes share one conditional distribution.
In the integration region of~\eqref{ana:near-cell}, $R$ approaches its supremum at the outer corner with $|w|=\delta_{\rm r}$ and $v=-\delta_{\rm r}$ in the reflected coordinates of part~\ref{app:angle}.
There, $1-R/P_0^{\rm zero}(N)$ increases strictly to first order in each inward coordinate.
For position this follows from~\eqref{pf:Fr} and~\eqref{pf:Fz}.
For the two errors it follows by differentiating~\eqref{pf:cos} at $0<g_{\rm edge}<\pi/2$.

The three position coordinates and the two receive pointing errors are independent and uniformly distributed.
Their joint density is therefore constant near each limiting corner.
If we measure each variable from its limiting value, the region of insufficient power is, to first order, a simplex with all five intercepts proportional to $t$.
Its volume is thus proportional to $t^5$, which accounts for the fifth power in~\eqref{ana:fifth}.
More precisely, along each inward unit direction the boundary radius is $t$ divided by the directional slope, plus $O(t^2)$.
The slopes are uniformly positive, so implicit differentiation gives the reciprocal slope plus $O(t)$ for the radial derivative with respect to $t$.
Integrating the fifth power of the radius and differentiating gives
\begin{equation}
 \lim_{t\to0^+}\frac{G(t)}{t^5}=C_N,
 \label{pf:corner-tail}
\end{equation}
\begin{equation}
 \lim_{t\to0^+}\frac{G'(t)}{t^4}=5C_N .
 \label{pf:shell}
\end{equation}

Narrowing the beam by $b>0$ radians can now cause misses.
By~\eqref{pf:cos}, the transmit offset peaks at $|w|=\delta_{\rm t}$, $v=-\delta_{\rm t}$ and $g=\delta_{\rm t}/2$.
Moving either error inward increases $\cos\phi$ to first order.
In elevation, the first derivative vanishes and the second is positive.
A miss therefore requires both errors within $O(b)$ of their extremes and $g$ within $O(\sqrt b)$ of $\delta_{\rm t}/2$.
Conversely, sufficiently small fixed multiples of these widths guarantee a miss.
Integrating along rays in the half-spacing gives a bounded, positive elevation density there.
The three widths thus yield a miss probability of order $b^{5/2}$.
The same order holds if we count only those missed receivers that would meet the power threshold if illuminated.
Restricting the rays to a short fixed range ensures a strict power margin while retaining positive elevation density.

The same reduction in half-angle multiplies the required power by $(1-\cos(\theta_{\rm cov}-b))/(1-\cos\theta_{\rm cov})$.
Thus power failures alone have probability $G(\varepsilon-s)$, where
\begin{equation}
 s=(1-\varepsilon)\left[
 \frac{1-\cos\theta_{\rm cov}}{1-\cos(\theta_{\rm cov}-b)}-1\right]
 .
\end{equation}
A first-order expansion gives $s/b\to\cot(\theta_{\rm cov}/2)$ as $b,\varepsilon$ tend to zero.
At an optimum,~\eqref{ana:angle-bounds} gives $0<s<\varepsilon$.
The reduction $G(\varepsilon)-G(\varepsilon-s)$ in power failures is at most a constant times $b\varepsilon^4$ by~\eqref{pf:shell}, and has this order for $s\le\varepsilon/2$.
For a narrower beam to improve on full coverage, this reduction must exceed the probability of missing receivers that would otherwise meet the power threshold.
Comparing $b\varepsilon^4$ with $b^{5/2}$ gives $b=O(\varepsilon^{8/3})$ at every optimum.

Conversely, choosing $b=k\varepsilon^{8/3}$ for a sufficiently small fixed $k>0$ recovers at least a positive constant times $k\varepsilon^{20/3}$ while losing at most a constant times $k^{5/2}\varepsilon^{20/3}$.
The net improvement is therefore of order $\varepsilon^{20/3}$.
The upper bound on recovery forces every optimal $b$ to be at least of order $\varepsilon^{8/3}$, proving~\eqref{ana:gap}.
Since $20/3>5$, the improvement leaves the leading term in~\eqref{pf:corner-tail} unchanged, which proves~\eqref{ana:fifth} and~\eqref{ana:ratio}.

\bibliographystyle{IEEEtran}
\bibliography{references}
\end{document}